\documentclass[a4paper,fleqn]{cas-dc}
\usepackage{placeins}
\usepackage[authoryear]{natbib}
\usepackage{amsthm}

\newtheorem{assumption}{Assumption}
\newtheorem{proposition}{Proposition}
\newtheorem{theorem}{Theorem}

\newdefinition{rmk}{Remark}
\newproof{pf}{Proof}
\newproof{pot}{Proof of Theorem \ref{thm2}}
\usepackage[caption=false]{subfig}
\usepackage{float}        
\usepackage{placeins}     
\usepackage{afterpage} 
\newtheorem{definition}{Definition}
\usepackage{graphicx} 
\graphicspath{{figs/}{./}}

\def\tsc#1{\csdef{#1}{\textsc{\lowercase{#1}}\xspace}}
\tsc{WGM}
\tsc{QE}
\tsc{EP}
\tsc{PMS}
\tsc{BEC}
\tsc{DE}

\begin{document}
\let\WriteBookmarks\relax
\def\floatpagepagefraction{1}
\def\textpagefraction{.001}
\shorttitle{Nonlinear Contact Force Regulation in Coupled Systems}
\shortauthors{Hazini, Dasdemir, Hakvoort}

\title [mode = title]{Nonlinear contact force regulation in coupled Euler--Lagrange systems: Application to robotic grasping}

\author{Mohaddese Hazini}[orcid=0009-0009-5732-8692]
\cormark[1]


\ead{m.hazini@utwente.nl}

\ead[url]{https://people.utwente.nl/m.hazini}

\credit{}

\affiliation{organization={University of Twente, Department of Mechanics of Solids, Surfaces \& Systems (MS3), Chair of Control and Mechatronics},
            city={Enschede},
            country={Netherlands}}

\author{Janset Dasdemir}


\ead{j.dasdemir@utwente.nl}

\ead[url]{https://people.utwente.nl/j.dasdemir}

\credit{}

\author{Wouter B.J. Hakvoort}


\ead{w.b.j.hakvoort@utwente.nl}

\ead[url]{https://people.utwente.nl/w.b.j.hakvoort}

\credit{}

\cortext[1]{Corresponding author}



\begin{abstract}
This research proposes a control method to address force control during the grasping of an object with an underactuated gripper that incorporates stiffness in its passive joints, typically realized through flexure joints.
The grasp phase is initiated once the fingers get in contact with the object, which imposes geometric constraints on the system. The number of constraints, degrees of freedom, and control inputs should satisfy the actuation criterion.  A Lyapunov-based control design is employed to transfer the system from the initial state to a target desired equilibrium point in which the contact forces converge to the desired force, and stability is proved to guarantee a smooth, stable transition. The method is illustrated with a gripper consisting of a thumb paired with an underactuated index finger that attempts to pinch grasp a circular object. Numerical results demonstrate the effectiveness of the proposed controller in achieving contact force regulation. 
\end{abstract}

\begin{highlights}
\item New generalized control strategy for force regulation in gripper--object systems. 
\item  Forces are controlled through the mathematical mapping of equilibrium configuration.
\item Achieves stable grasp and force regulation using fewer actuators.
\item Lyapunov-based controller with formal asymptotic stability proof. 
\item Sensor-free approach relies on predictable elastic deformation of flexure joints.
\end{highlights}

\maketitle
\section{Introduction}
When it comes to grasping an object with a gripper, whether the task is simply a pick and place, or any other form of in-hand manipulation, the first phase after contact is to have a stable grasp, where the end-effector first engages with the object and stabilizes the grasp to achieve a desired contact force. This makes precise force control a key determinant of a successful grasp, as excessive gripping force can damage the object, whereas insufficient force may lead to slippage during manipulation. This study proposes a control framework for achieving stable grasping with a flexure-based underactuated gripper, without relying on force-sensor feedback to regulate contact forces.

Robot grippers are widely used in industry, and every application requires a balanced trade-off between accuracy, efficiency, complexity, reliability, and cost (\cite{loukatos2025low}). Emerging applications, such as agricultural harvesting, require new research in balancing these trade-offs. Robot grippers in agriculture are expensive and complex (\cite{jha2019comprehensive,syafeeza2022robotic}), so the need for affordable yet precise grippers is still an open question. To effectively replace workers, grippers need to be low-cost to manufacture, cleanable, or easy to replace (\cite{elfferich2022soft,Serdean2023Maintenance}). In both cases, flexure-based grippers offer a solution. Flexures are also low maintenance, with no need for lubrication, making them cost-effective and suitable in applications where cost efficiency and low maintenance are desired design variables. Furthermore, precision is an important consideration.
 Force control and object manipulation usually rely on sensory feedback (\cite{huo2025observer,suebsomran2018development,zhou2022sensory,tripicchio2023towards}), though it is not practical or financially feasible to use sensors in agricultural handling tasks. Moreover, force sensors are fragile and may not be robust to contamination.  When operating in the harsh, dirty environment of a field, sensors may become blocked by dirt or break during operation. This makes it important to avoid using sensors on the surface of the gripper.
 While eliminating force sensors can reduce cost and maintenance, the gripper can still be further simplified by reducing the number of actuators. To achieve good dexterity, grippers are usually fully actuated, making them complex and expensive (\cite{liu2016development,wimboeck2006passivity}). Therefore, this work focuses on developing a control framework tailored to be implemented on underactuated, sensorless grippers.

When it comes to underactuation in the grippers, the choice of force transmission from the actuated to passive joints or degrees of freedom is important for precise force control without force sensors. Tendon-driven is one of the popular choices in underactuated grippers (\cite{zhang2022design,do2023tendon,ozawa2009design}). Even though a tendon- or cable-driven underactuated gripper exhibits shape adaptability due to the passive joints, it suffers from high friction and hysteresis (\cite{kato2016tendon,mottard2017underactuated,wu2017development}), making the force prediction less reliable.
 Unlike conventional joints, flexures are frictionless and rely on elastic deformation rather than components sliding on each other, making them immune to hysteresis and backlash (\cite{dwarshuis2025design,kang2005analysis,tschiersky2024flexure}), which   helps achieving a reliable and predictable model, an important factor specially when force sensors are removed and force control is relying on model accuracy. To this end, flexures are considered a suitable means for force transmission between the actuator and the passive degrees of freedom. 

Although underactuation of the end-effector brings shape adaptability and simplicity in design, it makes precise control and theoretical analysis more complex (\cite{he2019underactuated}), which is the main challenge in the present study. In this study, a control method is developed to regulate the force in a pinch-grasp using an underactuated gripper with flexure joints. The method is suited for cases that meet our specific mobility criterion, where the number of actuators equals the degrees of freedom of object plus fingers minus the number of contact constraints. As an example, we consider an underactuated planar gripper with an index finger and a thumb to pinch-grasp a circular object to achieve the desired contact force while maintaining stability. The method is inspired by the work of Arimoto and his colleagues on stable grasp of a rectangular object through a two-finger robot gripper (\cite{arimoto2003stability}). However, the gripper in that study was fully actuated, and together with the object and constraints, the system turns into an over-actuated control system, giving more freedom in control design. In a similar study, they prove the stability of a grasp in a fully actuated gripper with soft fingertips (\cite{arimoto2000dynamics})
, where the added softness helps prove stability; however, the extra two degrees of freedom generated by the deflection in the soft fingertip are not taken into account. In our study, we propose a control design that achieves a stable pinch grasp with half the number of actuators used in the previous studies and with rigid fingertips that do not result in extra degrees of freedom. The method is applied on a case study with a different geometry that matches our actuation criterion and suits the target application of agricultural harvesting.

The main contributions of this paper are summarized as follows: 
\begin{itemize}
  \item Model-Based Force Regulation via Flexures: We propose a new control strategy that achieves precise contact force tracking by exploiting the intrinsic stiffness of flexure joints, eliminating the need for external force feedback. The proposed sensor-free control strategy relies on the predictable elastic deformation of flexure joints. By eliminating friction and backlash, these joints allow contact forces to be regulated through a mathematical mapping of the joint stiffness and the equilibrium configuration.
  \item Unified Analytical Approach for Constrained Underactuated Dynamics: This work introduces a rigorous analytical approach to handle the coupled gripper--object dynamics, explicitly incorporating the system's constraint geometry and contact-induced forces within a unified formulation.
  \item Actuation Efficiency and Design Simplicity: We demonstrate that stable pinching and force control can be successfully maintained with significantly fewer actuators compared to traditional fully actuated designs. 
  \item Lyapunov-Based Controller Design and Stability Analysis: A nonlinear control law is developed with a formal stability proof based on LaSalle's Invariance Principle, ensuring that the system state and contact forces asymptotically converge to their target values.
\end{itemize}

The remainder of this paper is organized as follows. First, the actuation criterion and assumptions are introduced. The general control framework is then presented by specifying the controller that achieves the desired contact force while ensuring asymptotic stability. The proposed method is subsequently illustrated through a case study, which includes the kinematic analysis of the system and the formulation of the constraints and equations of motion. The proposed control structure is then implemented on this specific example and its effectiveness is demonstrated through simulations.
\section{Preliminaries}
This section introduces the structural and geometric definitions necessary to describe the constrained motion of the system for subsequent modeling, analysis, and control design.
\subsection*{System Coordinates}
Let $q \in \mathbb{R}^{n_q}$ be the gripper's generalized coordinates, partitioned as
\[
q =
\begin{bmatrix}
\varphi \\
\psi
\end{bmatrix},
\qquad
\varphi \in \mathbb{R}^{n_\varphi}, \;
\psi \in \mathbb{R}^{n_\psi}, \;
n_q = n_\varphi + n_\psi,
\]
where $\varphi$ represents the actuated coordinates and $\psi$ denotes the passive (e.g., elastic or flexure-based joints ) ones.
The object configuration is given by $z \in \mathbb{R}^{n_z}$.  
The total system configuration is
\[
\zeta =
\begin{bmatrix}
\varphi \\
\psi \\
z
\end{bmatrix}
\in \mathbb{R}^{n_\zeta},
\qquad
n_\zeta = n_\varphi + n_\psi + n_z .
\]
\subsection*{Constraint Geometry}
The interaction between the gripper and object imposes $n_c$ holonomic constraints, modeled by a sufficiently smooth function
\[
\mathcal{C}(q,z) = 0,
\qquad
C : \mathbb{R}^{n_{\zeta}} \rightarrow \mathbb{R}^{n_{\mathcal{C}}}.
\]
The set of configurations satisfying the constraints defines the constraint-consistent manifold
\[
\mathcal{M} := \{\zeta \in \mathbb{R}^{n_\zeta} \mid \mathcal{C}(q,z)=0\}.
\]
Assuming that the constraint Jacobian
$
J_{C,\zeta} := \frac{\partial \mathcal{C}}{\partial \zeta}
$
has full row rank, $\mathcal{M}$ is an embedded submanifold of dimension
\[
\dim(\mathcal{M}) = n_\zeta - n_c .
\]
\subsection*{Tangent Space of Admissible Motions}
The tangent space to the constraint manifold at any configuration $\zeta \in \mathcal{M}$ is given by
\[
T_\zeta \mathcal{M}:= \{\delta\zeta \in \mathbb{R}^{n_\zeta} \mid J_{\mathcal{C},\zeta}(\zeta)\,\delta\zeta = 0\}.
\]

The elements $\delta\zeta \in T_\zeta \mathcal{M}$ represent virtual displacements that do not violate the contact constraints and characterize all admissible instantaneous velocities at $\zeta$.

\subsection*{Coordinate reduction}

Define the combined passive and object coordinates as
\[
\eta :=
\begin{bmatrix}
\psi \\
z
\end{bmatrix}
\in \mathbb{R}^{n_\psi+n_z},
\qquad
\zeta =
\begin{bmatrix}
\varphi \\
\eta
\end{bmatrix}.
\]
Let
\[
J_{\mathcal{C},\varphi} := \frac{\partial \mathcal{C}}{\partial \varphi},
\qquad
J_{\mathcal{C},\eta} := \frac{\partial \mathcal{C}}{\partial \eta}.
\]
Assuming $J_{C,\eta}$ is nonsingular in a neighborhood of interest, the Implicit Function Theorem ensures the existence of a smooth local map $\eta = h(\varphi)$ satisfying
\[
\mathcal{C}(\varphi, h(\varphi)) = 0.
\]
Differentiating with respect to time yields
\[
\dot{\eta} = \mathcal{J}_{\zeta , \varphi} \,\dot{\varphi},
\qquad
\mathcal{J}_{\zeta , \varphi} := -J_{\mathcal{C},\eta}^{-1} J_{\mathcal{C},\varphi}.
\]
Hence, the full configuration velocity can be expressed as
\begin{align}
    \dot{\zeta} = \tilde{\mathcal{J}}_{\zeta , \varphi} \, \dot{\varphi}, \quad \text{where } \quad\tilde{\mathcal{J}}_{\zeta , \varphi} :=  \begin{bmatrix}
        I \\ \mathcal{J}_{\zeta , \varphi}
    \end{bmatrix}.   \label{Fq2}
\end{align}

\begin{assumption}[Actuation Criterion] \label{assum}
To ensure full actuation along the constraint-consistent manifold, the following actuation criterion should be satisfied:
\[
n_\varphi = \dim(\mathcal{M}) = n_q + n_z - n_c,
\]
together with the rank condition
\[
\mathrm{rank}(\tilde{\mathcal{J}}_{\zeta , \varphi}) = n_\varphi,
\qquad \forall \zeta \in \mathcal{M}.
\]
\end{assumption}
\subsection*{Virtual Work and Constraint Forces}
The holonomic constraints are enforced through internal contact forces $F \in \mathbb{R}^{n_c}$, represented as Lagrange multipliers. According to the principle of virtual work,
\[
\delta \zeta^\top J_{C,\zeta}^\top F = 0,
\qquad \forall \delta\zeta \in T_\zeta \mathcal{M}.
\]

Thus, $J_{C,\zeta}^\top F$ lies in the normal space to $T_\zeta \mathcal{M}$, emphasizing that constraint forces are orthogonal to the set of admissible motions, which is a key structural property used in the stability analysis.

\section{Problem Statement}
We consider a flexure-based gripper interacting with a rigid object through holonomic contact constraints, and describe the resulting multibody dynamics within a Lagrangian framework.
The dynamics of the gripper are governed by
\begin{align}
     M(q)  \ddot{q} + C_c (q, \dot{q}) \dot{q} + S_\psi^\top \, \tau(\psi)  
     -  J_{\mathcal{C},q}^{\top} \mathcal{F} = S_{\varphi}^\top \, \mathbf{U}, \label{eom-g} 
 \end{align}
 while the motion of the grasped object satisfies
 \begin{align}
 M_o \ddot{z} - J_{\mathcal{C},z}^{\top} \mathcal{F} = 0. \label{eom-o} 
\end{align}
where \( M(q) \in   \mathbb{R}^{n_q \times n_q} \) is the inertia matrix of the gripper, and \( M_o \in   \mathbb{R}^{n_z \times n_z} \) denotes the object's generalized inertia matrix.
$M(q)$ and $M_o$ are symmetric and positive definite. Furthermore, $ C_c(q, \dot{q})$ represents the Coriolis and centrifugal effects, such that the matrix $\dot{M}(q) - 2C_c(q, \dot{q})$ is skew-symmetric.

The controller input vector $\mathbf{U} \in \mathbb{R}^{n_{\varphi}}$ denotes the set of control inputs associated with the active degrees of freedom. 
The selection matrix $S_\varphi$ is defined through
$\varphi = S_\varphi \, q$.

Consistent with the earlier description, the gripper's $n_q$ degrees of freedom are partitioned into $n_{\varphi}$ active and $n_{\psi} = n_q - n_{\varphi}$ passive degrees of freedom. These passive degrees of freedom generate torque contributions $\tau(\psi) \in\mathbb{R}^{n_{\psi}}$ characterized by linear flexure stiffness:
\begin{equation}
    \tau_i = k_i \,(\psi_i - \psi_{0,i}), 
    \label{linearstiffness}
\end{equation}
where $k_i$ is the stiffness coefficient and $\psi_{0,i}$ is the corresponding rest position for the $i-th$ coordinate.

The selection matrix $S_{\psi}  \in \mathbb{R}^{n_\psi \times n_q}$ is defined through $\psi = S_\psi \, q$.

\begin{definition}\label{defin} The target equilibrium point is a configuration $\zeta^* \in \mathbb{R}^{n_{\zeta}}$ where the system satisfies the static equations of motion under a prescribed contact force $F_d \in \mathbb{R}^{n_c}$. At this configuration, the internal forces generated by the system balance the applied contact force, and the object remains stationary.
\end{definition}
The desired contact force $\mathcal{F}_d $ is assumed to lie in the null space of the object's constraint Jacobian,
\[
\mathcal{F}_d  \in \text{ker}(J_{\mathcal{C},z}^\top (\zeta^*)),
\]
which ensures that it does not induce unintended motion of the object.

To obtain the equilibrium conditions, the time derivatives in the full-order dynamics of the gripper in \eqref{eom-g}, are set to zero, and the desired contact force $F_d$ is substituted for the contact force $F$. The actuation input is eliminated by pre-multiplying the resulting equation by the selection matrix $S_\psi$, yielding:
\begin{align}
   g_{m}(q) = \tau(q) -  
 S_\psi \, J_{\mathcal{C},q}^{\top}\, \mathcal{F}_d =0, \quad g_m \in \mathbb{R}^{n_{\psi}\times 1}
 \label{tau_d}
\end{align}
which characterizes the equilibrium of passive joints under elastic restoring forces and contact-induced torques. Since $S_\varphi$ and $S_\psi$ form a complementary decomposition of the configuration space $q \in \mathbb{R}^n$, they satisfy:
\[
S_\psi S_\varphi^\top = 0, \quad S_\psi S_\psi^\top = I.
\]

The remaining equilibrium equations
\[
 g_o(\zeta) = 0 , \quad g_o \in \mathbb{R}^{(n_{\varphi}-n_{\psi})\times 1},
\]
correspond to the independent scalar constraints implied by $J_{C,z}^\top(\zeta) \mathcal{F}_d =0 $.

These equations define a constraint-consistent static equilibrium condition through the following map:
\[
g(\zeta) = 
\begin{bmatrix}
g_m(q) \\
g_o(\zeta)
\end{bmatrix} = 0. 
\] 
The primary control objective is to steer the system toward a constraint-consistent equilibrium configuration $\zeta^*$, where internal contact forces match the desired values $\mathcal{F}_d $ and the object remains stationary. The following assumptions are considered to provide a formal basis for the analysis:

\begin{itemize}
\item The controller does not rely on force-sensing feedback to regulate the interaction.
\item Full state measurement is available through onboard sensors or vision-based estimation techniques (\cite{Jonker2025}).
\item The gripper satisfies the previously stated Assumption~\ref{assum} and the derivative of the constraints with respect to the passive coordinates is non-singular.
\end{itemize}
Under the actuation criterion, the regularity condition on the constraint Jacobian 
$J_{C,\eta}$, and the rank condition on $\tilde{J}_{\zeta, \varphi}$, the reduced coordinates are well-defined in a neighborhood of the equilibrium. These conditions 
ensure that constraint-consistent motion can be fully characterized and regulated 
through the actuated variables alone.This formulation provides the foundation for the control design 
introduced in the next section.

\section{Control Framework and Stability Analysis}
In this section, a control strategy is proposed to achieve the aforementioned control objective by regulating the system toward a target configuration $\zeta^*$. 
Under the regularity and smoothness assumptions introduced in the previous sections, the configuration $\zeta^*$ is defined by the equilibrium condition 
\[ g(\zeta) = [g_m^\top(q),\; g_o^\top(\zeta)]^\top = 0,\]
and serves as an equilibrium point for the closed-loop system within a neighborhood $\mathcal{D} \subset \mathbb{R}^{n_\zeta}$. 
Based on this formulation, the following control law is introduced:
\begin{align}
    U &=  - K_d \dot{\varphi}- \tilde{\mathcal{J}}_{\zeta , \varphi}^\top  
      \{ \mathbf{J}_{g_o,\zeta}^\top\, K_p\, g_o
    - \begin{bmatrix}
I^{n_q\times n_q} \\[6pt]
0^{n_z\times n_q}
\end{bmatrix} \times
 \notag \\ 
 &
S_{\psi}^{\top} \, S_{\psi} \, J_{\mathcal{C},q}^{\top}\, \mathcal{F}_d 
 -
\mathcal{J}_J(\zeta)^\top \, (S_\psi^\top K_c g_{m} \otimes \mathcal{F}_d) \}, \label{u}
\end{align}

where $K_c = \text{diag}(k_1, \dots, k_{n_\psi})^{-1} \in \mathbb{R}^{n_\psi \times n_\psi} $is the diagonal matrix representing the compliance of the passive joints. The matrix $\mathbf{J}_{g_o, \zeta}$ denotes the Jacobian of the equilibrium condition $g_o$, and $\mathcal{J}_J(\zeta)$ represents the Jacobian of the vectorized constraint matrix, $\text{vec}(J_{C,q})$, with respect to $\zeta$, utilized in the subsequent stability analysis. Furthermore, $K_p \in \mathbb{R}^{(n_{\varphi}-n_{\psi}) \times (n_{\varphi}-n_{\psi})}$ and $K_d \in \mathbb{R}^{n_{\varphi} \times n_{\varphi}}$ are diagonal matrices containing the positive control gains and damping coefficients, respectively. 

To ensure the well-posedness of the closed-loop system and to enable a local stability analysis, we first characterize the equilibrium properties of the target configuration $\zeta^*$. 
In particular, we establish conditions under which $\zeta^*$ is a locally unique equilibrium point of closed-loop dynamics.

\begin{proposition}
\label{prop}
Consider the constrained gripper--object system \eqref{eom-g} -- \eqref{eom-o} under the control law \eqref{u}.
Let the target configuration $\zeta^*$ be characterized by the equilibrium condition
$g = [g_m^\top, g_o^\top]^\top = 0$.
This configuration $\zeta^*$ is a locally unique equilibrium configuration of the closed-loop system
within a neighborhood $\mathcal{D} \subset \mathbb{R}^{n_\zeta} of \zeta^*$, provided that the matrix 
\begin{align}
 \hspace{-2em}
\mathbf{M}_g = \tilde{\mathcal{J}}_{\zeta , \varphi}^\top \begin{bmatrix} \begin{bmatrix}
0^{n_\varphi \times n_\psi} \\[4pt]
I^{n_\psi \times n_\psi} \\[4pt]
0^{n_z \times n_\psi}
\end{bmatrix}
 -\mathcal{J}_J(\zeta)^\top \, (S_\psi^\top K_c  \otimes \mathcal{F}_d) & \mathbf{J}_{g_o,\zeta}^\top\, K_p \end{bmatrix},
 \label{M_g}
 \end{align}
is full rank within a neighborhood of g = 0, and the Jacobian matrix
\begin{align}
\mathbf{M}_{\zeta} = \frac{\partial \begin{bmatrix}
    C & g
\end{bmatrix}^\top}{\partial \zeta}, \label{M_zeta}
\end{align}
 is nonsingular at $ \zeta = \zeta^*$.
\end{proposition}
\begin{proof}
To investigate the uniqueness of the equilibrium point, we consider the static equilibrium of the closed-loop system by setting all time derivatives in \eqref{eom-g}--\eqref{eom-o} to zero. This results in the following closed-loop static equation:
\begin{align}
 \begin{bmatrix} S_\psi^\top \, \tau(\psi)\\ 0^{n_z \times 1}\end{bmatrix}  -  J_{\mathcal{C},\zeta}^\top  \mathcal{F} = \begin{bmatrix} S_{\varphi}^\top \, \mathbf{U}^s \\ 0^{n_z \times 1}\end{bmatrix}, \label{e7}
 \end{align}
where $J_{C,\zeta}^\top = \text{diag}(J_{C,q}^\top, J_{C,z}^\top)$ represents the partitioned constraint Jacobian.

The control effort $\mathbf{U}_s$ is obtained by setting the velocity-dependent terms in \eqref{u} to zero
\begin{align}
    U_s &=  - \tilde{\mathcal{J}}_{\zeta , \varphi}^\top  
      \{ \mathbf{J}_{g_o,\zeta}^\top\, K_p\, g_o
 - \begin{bmatrix}
I^{n_q\times n_q} \\[6pt]
0^{n_z\times n_q}
\end{bmatrix} S_{\psi}^{\top} \, S_{\psi} \, J_{\mathcal{C},q}^{\top}\, \mathcal{F}_d 
 \notag
 \\
 &
-\mathcal{J}_J(\zeta)^\top \, (S_\psi^\top K_c g_{m} \otimes \mathcal{F}_d) \}, \end{align}
which can be rearranged as follows:

\begin{align}
 U_s &=- \tilde{\mathcal{J}}_{\zeta , \varphi}^\top  
      \{ \mathbf{J}_{g_o,\zeta}^\top\, K_p\, g_o
-\begin{bmatrix}
0^{n_\varphi \times n_\psi} \\[4pt]
I^{n_\psi \times n_\psi} \\[4pt]
0^{n_z \times n_\psi}
\end{bmatrix} \, S_{\psi} \, J_{\mathcal{C},q}^{\top}\, \mathcal{F}_d 
 \notag
 \\
& -\mathcal{J}_J(\zeta)^\top \, (S_\psi^\top K_c  \otimes \mathcal{F}_d)g_{m}\}. \label{US}
\end{align}
Premultiplying \eqref{e7} by $\tilde{\mathcal{J}}_{\zeta , \varphi}^\top$ results in the static closed-loop equilibrium equation in the active coordinates. This yields the following expression:
\begin{align}
   & \tilde{\mathcal{J}}_{\zeta , \varphi}^\top \begin{bmatrix} S_\psi^\top \, \tau(\psi)\\ 0^{n_z \times 1}\end{bmatrix} -\tilde{\mathcal{J}}_{\zeta , \varphi}^\top \begin{bmatrix} S_{\varphi}^\top \, \mathbf{U}_s \\ 0^{n_z \times 1}\end{bmatrix}= \notag
    \\
    &
    \tilde{\mathcal{J}}_{\zeta , \varphi}^\top \begin{bmatrix}
0^{n_\varphi \times n_\psi} \\[4pt]
I^{n_\psi \times n_\psi} \\[4pt]
0^{n_z \times n_\psi}
\end{bmatrix} \tau(\psi) - \mathbf{U}_s = 0.
\end{align}
Substituting $U_s$ helps linearize the closed-loop static equations with respect to
$g = \begin{bmatrix} g_o \\ g_m \end{bmatrix}$ as:

\begin{align}
&\tilde{\mathcal{J}}_{\zeta , \varphi}^\top \{\begin{bmatrix}
0^{n_\varphi \times n_\psi} \\[4pt]
I^{n_\psi \times n_\psi} \\[4pt]
0^{n_z \times n_\psi}
\end{bmatrix}
 -
\mathcal{J}_J(\zeta)^\top \, (S_\psi^\top K_c  \otimes \mathcal{F}_d)\}g_{m}
\notag
\\
&
+ \tilde{\mathcal{J}}_{\zeta , \varphi}^\top \{ \mathbf{J}_{g_o,\zeta}^\top\, K_p\, \}g_o 
= 
\mathbf{M}_{g}  \begin{bmatrix} g_m \\ g_o \end{bmatrix}
 =0. \label{eqs}
\end{align}

where $\mathbf{M}_g$ is defined as in \eqref{M_g}. If $\mathbf{M}_g$ is full rank, the only solution to \eqref{eqs} is $g = 0$, implying $g_m = 0$ and $g_o = 0$. Given that $g(\zeta^*) = 0$ and the Jacobian$ M_\zeta$ in \eqref{M_zeta} is non-singular at $\zeta^*$, the Implicit Function Theorem (IFT) guarantees that $\zeta^*$ is the locally unique equilibrium point of the system. This completes the proof. 
\end{proof}

Building upon the existence of the unique equilibrium configuration \(\zeta ^{*}\), we now characterize the dynamic behaviour of the closed-loop system. To this end, the following theorem establishes the convergence of the system trajectories toward the target state.

\begin{theorem}\label{theo}
Consider the gripper--object system \eqref{eom-g}--\eqref{eom-o} satisfying Assumption~\ref{assum}. Under the control law \eqref{u} and the conditions of Proposition~\ref{prop}, the equilibrium point $(\zeta^*, \mathbf{0})$ of the closed-loop system is locally asymptotically stable in the sense of Lyapunov. Specifically, there exists a positively invariant compact set $\mathcal{D}_0 \subset \mathcal{D}$ containing $(\zeta^*, \mathbf{0})$ such that all trajectories initialized in $\mathcal{D}_0$ satisfy: 
\[ \lim_{t \to \infty} (\zeta(t), \dot{\zeta}(t)) = (\zeta^*, \mathbf{0}).\]
\end{theorem}

\begin{proof}
To prove the Theorem~\ref{theo}, the following positive definite function is considered :
\begin{align}
    \mathcal{V} = \mathcal{K} +\frac{1}{2}g_o^\top K_p \, g_o +\frac{1}{2}  g_{m}^\top \, K_c\,  g_{m},\label{vg}
\end{align}
where \begin{align} \mathcal{K} = \frac{1}{2} \dot{q}^\top M \dot{q} +\frac{1}{2}\dot{z}^\top M_o \dot{z}, \end{align} is the kinetic energy of the system.

Taking the time derivative of $\mathcal{V}$ 
\begin{align}
    \frac{d}{dt}\mathcal{V} &= \frac{d}{dt}\mathcal{K} + \dot{g}_{o}^\top K_p\, g_o
+ \dot{g}_{m}^\top K_c\, g_{m} \notag \\
    &
    = \frac{d}{dt}\mathcal{K} +\dot{g}_{o}^\top K_p\, g_o + \dot{\tau}^\top K_c\, \tau  \notag
    \\
   & - \dot{\tau}^\top K_c\, S_\psi \, J_{\mathcal{C},q}^{\top}\, \mathcal{F}_d - \mathcal{F}_{d}^{\top} \, \dot{J}_{\mathcal{C},q} \, S_\psi^\top K_c\, g_{m}.
    \label{dv1}
\end{align}

Implementing the linear stiffness defined in \eqref{linearstiffness}:
\begin{align}
    \dot{\tau}^\top K_c\, \tau = \dot{q}^\top S_\psi^\top \tau. \label{e15}
\end{align}

Taking the sum of the inner product between the time derivative of coordinates and the corresponding equation of motion \eqref{eom-g}--\eqref{eom-o} and taking into account the skew-symmetric property arises from the mass matrix derivative adjusted by the Coriolis term results in:
\begin{align}
   & \frac{d\mathcal{K}}{dt} + \dot{q}^{\top} S_\psi^\top\tau - \{ \dot{q}^{\top} J_{\mathcal{C},q}^{\top} + \dot{z}^\top  J_{\mathcal{C},z}^\top \} \mathcal{F}   =\dot{q}^\top \, S_\varphi^\top \, U. \label{dk}
\end{align}
The contribution of $F$ vanishes as its coefficient is given by the time derivative of the constraint $\mathcal{C}$, which is zero:
\begin{align}
&
    \{ \dot{q}^\top J_{\mathcal{C},q}^{\top} + \dot{z}^{\top}  J_{\mathcal{C},z}^\top \} \mathcal{F}   = \{\mathcal{F}^\top\{ J_{\mathcal{C},q}\dot{q} +   J_{\mathcal{C},z}\dot{z} \}\}^\top   \notag \\ 
    & =\{ \mathcal{F}^\top\{\frac{d\mathcal{C}}{dt}  \}\}^\top =0. \label{dcons}
\end{align}
Enforcing \eqref{dcons} back in the equation \eqref{dk} results in the following power conservation
\begin{align}
    \frac{d\mathcal{K}}{dt} + \dot{q}^{\top}S_\psi^\top\tau  =  \dot{q}^\top \, S_\varphi^\top \, U. \label{power-res}
\end{align}
Inserting \eqref{e15} and  \eqref{power-res}  back in the derivative of the $\mathcal{V}$ in \eqref{dv1}
\begin{align}
    \frac{d}{dt}\mathcal{V} &= \dot{q}^\top \, S_\varphi^\top \, U 
     +  \dot{g}_{o}^\top K_p\, g_o -  \dot{\tau}^\top K_c\, S_\psi \, J_{\mathcal{C},q}^{\top}\, \mathcal{F}_d \notag
     \\ 
     & - \mathcal{F}_{d}^{\top} \, \dot{J}_{\mathcal{C},q} \, S_\psi^\top K_c\, g_{m}, \label{dv3}
 \end{align}
 considering the linear flexure stiffness defined in \eqref{linearstiffness} , allows the term $\dot{\tau}^\top K_c\, S_\psi$ to be rewritten with $\dot{\zeta}$ factored out
\begin{align}
    \dot{\tau}^\top K_c\, S_\psi = \dot{\psi}^\top S_{\psi} =  \dot{\zeta}^\top\,\begin{bmatrix}
I^{n_q\times n_q} \\[6pt]
0^{n_z\times n_q}
\end{bmatrix} S_{\psi}^{\top} S_{\psi}. \label{help}
 \end{align}
Since $\mathcal{F}_{d}^{\top} \, \dot{J}_{\mathcal{C},q} \, S_{\psi}^\top K_c \, g_{m}$ is a scalar resulting from an inner product between vectors and matrices, it can be equivalently expressed using the well-known property of the vectorization operator and exploiting the Vectorization--Kronecker Product Identity $a^\top B c= \mathrm{vec}(B)^\top (c \otimes a) \, $ (\cite{minka2000old}), 
\[
\mathcal{F}_{d}^{\top} \, \dot{J}_{\mathcal{C},q} \, S_{\psi}^\top K_c \, g_{m}= \mathrm{vec}(\dot{J}_{\mathcal{C},q})^\top \, (S_{\psi}^\top K_c g_{m} \otimes \mathcal{F}_d).
\]

Since $\dot{J}_{\mathcal{C},q}$ depends on $\zeta$,  the chain rule can be used to write the vectorized form of $\dot{J}_{\mathcal{C},q}$ as
\begin{align}
\mathrm{vec}(\dot{J}_{\mathcal{C},q}) &= \mathcal{J}_J(\zeta) \, \dot{\zeta}.
\end{align}

Substituting the Jacobian expression into the above
yields a term proportional to $\dot{\zeta}$ 

\begin{align}
\mathcal{F}_{d}^{\top} \, \dot{J}_{\mathcal{C},q} \, S_{\psi}^\top K_c \, g_{m} &= (\mathcal{J}_J(\zeta) \, \dot{\zeta})^\top \, (S_{\psi}^\top K_c g_{m} \otimes \mathcal{F}_d) \notag
\\
 &= \dot{\zeta}^\top \, {\mathcal{J}_J(\zeta)^\top \, (S_{\psi}^\top K_c g_{m} \otimes \mathcal{F}_d)}.
 \label{vect}
\end{align}
Incorporating the derivations in \eqref{help} and \eqref{vect} into \eqref{dv3}, the time derivative of $\mathcal{V}$ can be expressed in an affine form with respect to the time derivatives of the system coordinates
 \begin{align}
 \hspace{-2em}
   \frac{d}{dt}\mathcal{V} &= \dot{\varphi}^\top U 
     + \dot{\zeta}^\top\{ \mathbf{J}_{g_o,\zeta}^\top \, K_p\, g_o
    - \begin{bmatrix}
I^{n_q\times n_q} \\[6pt]
0^{n_z\times n_q}
\end{bmatrix} S_{\psi}^{\top} \,S_{\psi} \, J_{\mathcal{C},q}^{\top}\, \mathcal{F}_d 
    \notag
     \\ 
     &
-\mathcal{J}_J(\zeta)^\top \, (S_{\psi}^\top K_c g_{m} \otimes \mathcal{F}_d) \}.
    \label{dv3-2}
\end{align}
Because the actuation criterion is satisfied, the full--active velocity relation \eqref{Fq2} can be employed to write the $\frac{d}{dt}\mathcal{V}$ purely in the active coordinates
\begin{align}
    &\frac{d}{dt}\mathcal{V}= 
    \dot{\varphi}^\top  U 
      +\dot{\varphi}^\top  \tilde{\mathcal{J}}_{\zeta , \varphi}^\top \{ \mathbf{J}_{g_o,\zeta}^\top\, K_p\, g_o -
       \notag
    \\
    &
     \begin{bmatrix}
I^{n_q\times n_q} \\[6pt]
0^{n_z\times n_q}
\end{bmatrix} S_{\psi}^{\top} \, S_{\psi} \, J_{\mathcal{C},q}^{\top}\, \mathcal{F}_d  -\mathcal{J}_J(\zeta)^\top \, (S_{\psi}^\top K_c g_{m} \otimes \mathcal{F}_d) \}. \label{dv4}
\end{align}
Upon insertion of the proposed controller \eqref{u} in the time derivative \eqref{dv4}, it is straightforward to see
\begin{align}
    \frac{d}{dt}\mathcal{V} &=  -\dot{\varphi}^\top K_d\dot{\varphi}. \label{dv5}
\end{align}
The proposed Lyapunov function $V(\zeta, \dot{\zeta})$ is positive definite, and its time derivative along the trajectories is negative semidefinite. In particular, $\dot{V} = 0$ implies $\dot{\varphi} = 0$, which in turn yields  \( \dot{\zeta} = \widetilde{J}_\varphi(\zeta) \dot{\varphi} = 0 \). 
According to LaSalle's Invariance Principle, all trajectories initialized in a compact sublevel set $\mathcal{D}_0 = \{(\zeta, \dot{\zeta}) \mid V \leq c\}$ converge to the largest invariant set $\mathbf{M}$ contained in:

\[\mathcal {E} = \{ (\zeta, \dot{\zeta}) \in \mathcal{D}_0 \mid \dot{\mathcal{V}} = 0 \}.\]

On this invariant set $\mathbf{M}$, the condition $\dot{V} \equiv 0$  implies $\dot{\zeta} \equiv 0$ and hence $\ddot{\zeta} \equiv 0 $. Substituting this into the closed-loop equations of motion \eqref{eom-g}--\eqref{eom-o} reduces the dynamics to the static equilibrium condition $g(\zeta) = 0$. 
By Proposition~\ref{prop} , the equilibrium condition $g(\zeta) = 0$ admits a locally unique solution $\zeta = \zeta^*$ within the neighborhood $\mathcal{D}$.  Since the invariant set $\mathcal{D}_0$ is chosen such that the configuration component
of any admissible state $(\zeta,\dot{\zeta}) \in \mathcal{D}_0$ satisfies $\zeta \in \mathcal{D}$.
It follows that the largest invariant set $\mathbf{M} \subset \mathcal{E}$
reduces to the singleton $\{(\zeta^*, \mathbf{0})\}$. This establishes the local asymptotic stability of the equilibrium state. Furthermore, since the contact force F is uniquely determined by the static equilibrium condition at $\zeta^*$, it follows that $F \to \mathcal{F}_d $ as $ t \to \infty.$ 
\end{proof}
\section{Case study}
\begin{figure*}[t]
    \centering
    \subfloat[Schematic view of the gripper pinching an object on a plane.\label{fig_left}]{
        \includegraphics[width=0.48\textwidth]{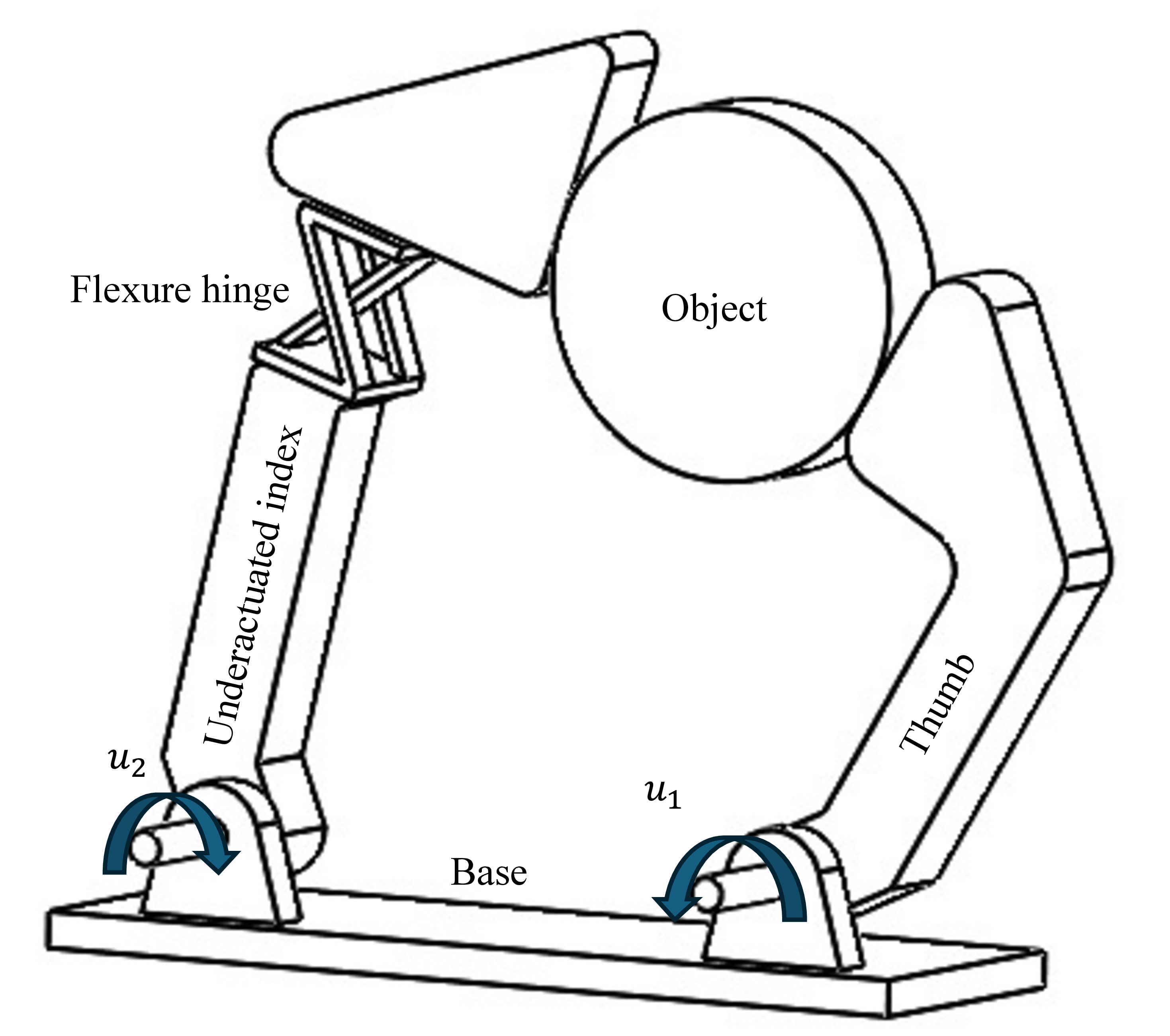}
    }
    \hfill
    \subfloat[Simplified drawing illustrating the system parameters.\label{fig_right}]{
        \includegraphics[width=0.48\textwidth]{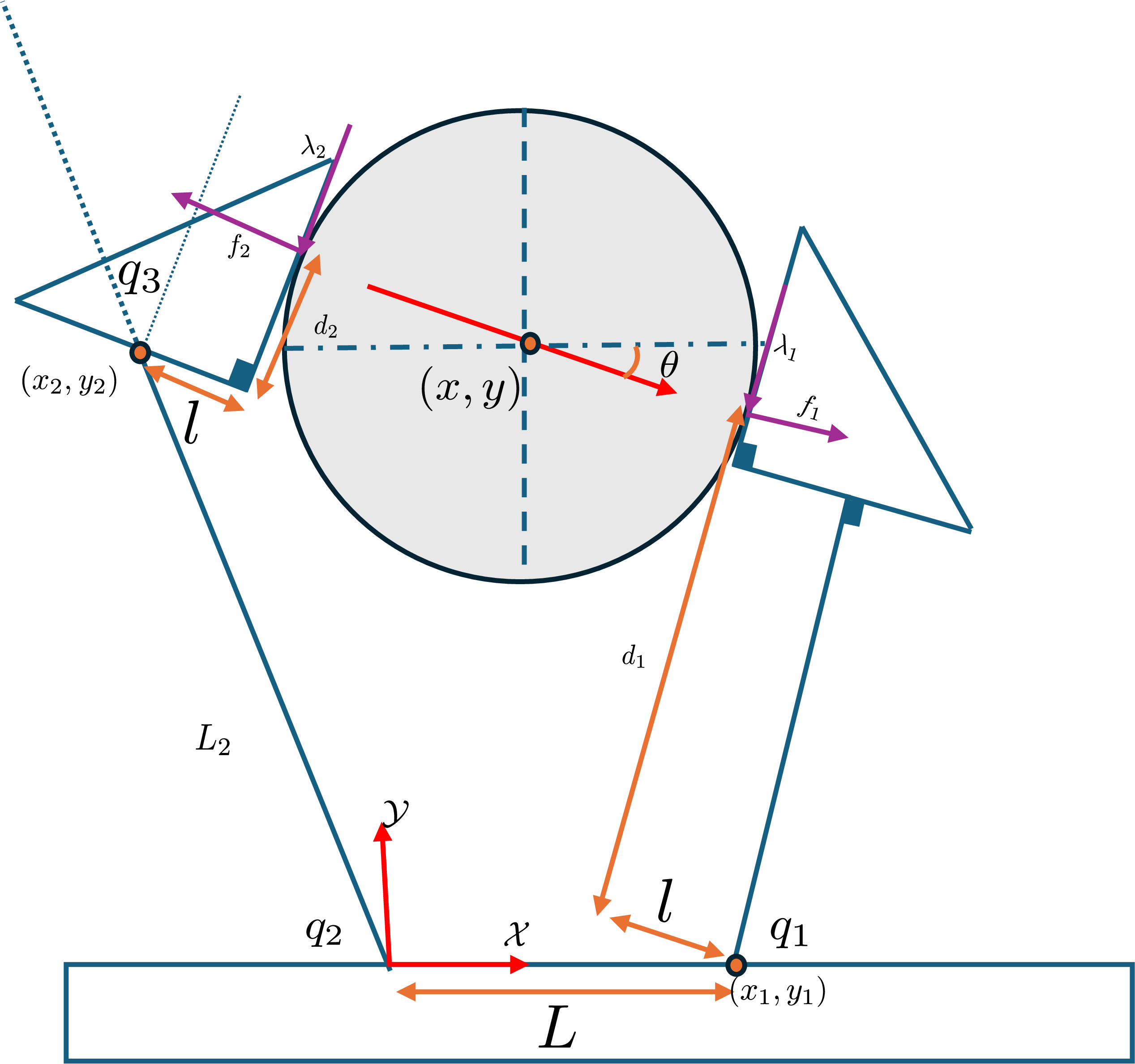}
    }
    \caption{Schematic view of the object demonstrating its physical characteristics.}
    \label{fig:combined}
\end{figure*}

The formulation and stability results developed in the previous section are now applied to a specific gripper--object configuration. In the following, the general framework is applied to a planar pinch-grasp scenario involving an index finger and a thumb with flat fingertips interacting with a circular object. As illustrated in Fig.~\ref{fig_left}, the index finger has two degrees of freedom, comprising an actuated base joint and a passive flexure joint located at its midpoint, resulting in an underactuated finger structure. The thumb is modeled as a single-degree-of-freedom link actuated at its base.

 The system is constrained to a plane, where gravity does not affect its dynamics. The combination of the gripper and object restricted on a plane results in a total of six degrees of freedom. The grasp phase begins with the fingers already in contact with the object. Sufficient friction is assumed to ensure pure rolling contact without slip. Therefore, each contact point gives rise to one normal non-penetration constraint and one tangential rolling constraint. 
 These four constraints reduce the system to overall two degrees of freedom, equal to two actuators, complying with the proposed actuation criterion.
 
 The contact forces dual to the constraints at each contact point are denoted as $\begin{bmatrix}
    f_1 & \lambda_1
\end{bmatrix}$ for the thumb contact point and $\begin{bmatrix}
    f_2 & \lambda_2
\end{bmatrix}$ for the index, which are depicted in Fig.~\ref{fig_right}.

\section{System Dynamics and Kinematic Analysis}
The physical parameters of the thumb-index gripper and object are listed in Table.~\ref {table} and illustrated in Fig.~\ref{fig_right}. The coordinates of the gripper are defined by the vector
\[
q = \begin{bmatrix}
q_{1} & q_{2} & q_{3}
\end{bmatrix}^\top .
\]
The active coordinates are given by
\[
\varphi = \begin{bmatrix}
q_{1} & q_{2}
\end{bmatrix}^{\top} ,
\]
which correspond to the base coordinates of the index finger and thumb, while
\[
\psi = q_{3},
\]
represents the passive coordinate associated with the flexure element. The object's position and orientation are defined as \[z = \begin{bmatrix}
    x & y & \theta
\end{bmatrix}^\top .\]

\begin{table}[!t]
\begin{center}
\caption{System Parameters and Simulation Settings}\label{table}
\begin{tabular}{|p{0.38\columnwidth}|c|c|c|}\hline
\textbf{Parameter Name} & \textbf{Symbol} & \textbf{Value} & \textbf{Unit} \\\hline
Index proximal inertia (CM)& $J_{l1}$           & $1.086\times 10^{-4}$ & kg$\cdot$m$^2$ \\
Index distal inertia(CM) & $J_{l2}$           & $5.011 \times 10^{-5}$ & kg$\cdot$m$^2$ \\
Thumb inertia(pivot)          & $J_{r}$           & $1.6\times 10^{-3}$ & kg$\cdot$m$^2$ \\
Index proximal mass             & $M_{l1}$           & 0.0451                & kg \\
Index distal mass             & $M_{l2}$          & 0.0451                & kg \\
Index proximal length           & $L_{2} $           & 0.17                 & m \\
Index distal length            & $L_{d2} $           & 0.1                 & m \\
Object weight            & $M$             & 0.4                  & kg \\
Object radius            & $R$             & $0.045$ & m \\
Object inertia           & $I$             & $4.05 \times 10^{-4}$ & kg$\cdot$m$^2$ \\
Distance between bases   & $L$             & 0.15                 & m \\
Distal Phalange Link     & $l$             & 0.05                & m \\
Initial rolled distance on the thumb   & $c_1$ & 0.0273                 & m \\
Initial rolled distance on the index &$c_2$ & 0.047                 & m \\
Flexure stiffness       & $k_3$           & 10                    & N$\cdot$m/rad \\
Initial flexure angle   & $q_{3,0}$      & 0.3903                   & rad \\
Desired contact force           & $F_d$           & 1.5                   & N \\
Stabilization gain       & $K_p$           & $ 0.1$ & - \\
Controller gain      & $k_{d_1}$           & $ 0.001$ & N$\cdot$s/m \\
Controller gain      & $k_{d_2}$           & $0.001$ & N$\cdot$s/m 
\\\hline
\end{tabular}
\end{center}
\end{table}
\subsection{Geometric Constraints}
The position of contact points corresponding to the thumb and the index finger is denoted by 
$O_1 = \begin{bmatrix} x_{01} & y_{01} \end{bmatrix}$ and $O_2 = \begin{bmatrix} x_{02} & y_{02}\end{bmatrix}$ , respectively.
The first set of constraints originates from the point-wise contact between the object and the fingertips (see Appendix~\ref{appendix:constraints} for the derivation):
\begin{align}
\mathcal{C}_1&:= (x_{01}-x)sin(q_1)-(y_{01}-y)cos(q_1) - R \notag \\ & =0,
\label{e5}
\\
\mathcal{C}_2&:= (x-x_{02})sin(q_2+q_3)+(y-y_{02})cos(q_2+q_3) \notag\\
&-R =0. 
\label{e6}
\end{align} 
Constraints  $ \mathcal{C}_{\mathcal{F}} = \begin{bmatrix}
    \mathcal{C}_1 & \mathcal{C}_2
\end{bmatrix}^\top$ are dual to the normal contact forces $\begin{bmatrix} f_1 & f_2 \end{bmatrix}^\top$.
In addition to point-wise contact, pure rolling between the circular object and the fingertips is imposed, leading to additional holonomic constraints. These constraints, denoted by $C_3$ and $C_4$, relate the displacement between the contact point and a fixed reference point on the corresponding finger to the arc-length traced along the object's surface. These constraints are formulated as:
\begin{align}
    \mathcal{C}_3 & := d_1 - \{ c_1 - R (\frac{\pi}{2} - \theta  -q_{1}) \} =0, \label{e9}
    \\
        \mathcal{C}_4 & := d_2 - \{c_2 - R (\frac{\pi}{2} + \theta -q_{2}-q_{3}) \} =0 ,\label{e10}
\end{align}
where $d_1$ and $d_2$ denote the instantaneous distances from the respective contact points to the distal phalanx (link) reference points of the thumb and index finger, respectively and $c_1$ and $c_2$ are constants representing the values of $d_1$ and $d_2$ when $q_{1}+\theta = \frac{\pi}{2} $ and $ q_{2}+q_{3}-\theta=\frac{\pi}{2}$ . The detailed derivation of $d_1$, $d_2$, and the full constraint formulation is provided in Appendix~\ref{appendix:d12}.

Constraints ${\mathcal{C}_{\Lambda}} = \begin{bmatrix}
    \mathcal{C}_3 & \mathcal{C}_4
\end{bmatrix}^\top$ are associated with the tangential forces $ \begin{bmatrix} 
\lambda_1 & \lambda_2\end{bmatrix}^\top$ .

\subsection{Equation of motion}
The dynamics of the gripper--object system are described within the Euler--Lagrange framework introduced in \eqref{eom-g}--\eqref{eom-o}. The corresponding equations of motion for the present configuration are given below

\begin{align}
    & M(q) \ddot{q} + C_c(q,\dot{q}) \dot{q} 
    + \mathcal{S}_{\psi}^\top  \tau_3 
     -  J_{\mathcal{C},{q}}^{\top} \, {F}
       = \mathcal{S}_{\varphi}^\top \, \begin{bmatrix}
         u_1 \\  u_2
     \end{bmatrix}, \label{eom-g1} \\
    & M_o \ddot{z} -  J_{\mathcal{C},{z}}^{\top} \, {F}  = 0. \label{eom-o1} 
\end{align}

Here, $M(q)$ denotes the gripper inertia matrix and $C_c(q,\dot{q})$ the associated Coriolis and centrifugal matrix. The matrix $M_o=diag(m,m,I)$ represents the object's generalized inertia matrix, including its translational mass $m$ and rotational inertia $I$.
The selection matrices are defined as
\[ \mathcal{S}_{\psi} =\begin{bmatrix} 0 & 0 & 1\end{bmatrix} ,\quad \mathcal{S}_{\varphi} = \begin{bmatrix}
           1 & 0 & 0 \\ 0 & 1 &0 
       \end{bmatrix}. \]

${F}=\begin{bmatrix}
    f_1 & f_2 & \lambda_1 & \lambda_2
\end{bmatrix}^\top$ is the vector of contact forces. $J_{\mathcal{C},{q}}^\top = \begin{bmatrix}
    J_{\mathcal{C}_{\mathcal{F}},q}^\top & J_{\mathcal{C}_{\Lambda},q}^\top
\end{bmatrix}$ and $J_{\mathcal{C},{z}}^\top = \begin{bmatrix}
    J_{\mathcal{C}_{\mathcal{F}},z}^\top & J_{\mathcal{C}_{\Lambda},z}^\top
\end{bmatrix}$, where  
 \( J_{\mathcal{C}_{\mathcal{F}},q} \) and \( J_{\mathcal{C}_{\Lambda},q} \) denote the Jacobians of the constraint sets 
\( \mathcal{C}_{\mathcal{F}} \) and \( \mathcal{C}_{\Lambda} \) with respect to the gripper coordinates 
\( q = \begin{bmatrix} q_{1} & q_{2} & q_3 \end{bmatrix}^\top \):

\begin{align} 
 & J_{\mathcal{C}_{\mathcal{F}},q}^{\top}  = \begin{bmatrix} -d_1  & 0\\
0 & -d_2-L_2 cos(q_3)\\
0 & -d_2 \end{bmatrix}, \label{Jcfq} \\
 &J_{\mathcal{C}_{\Lambda},q}^{\top}  = \begin{bmatrix} l & 0\\
0 &  l-L_2 sin(q_3)\\
0 & l\end{bmatrix}, \end{align}

and $J_{\mathcal{C}_{\mathcal{F}},z}$ and $J_{\mathcal{C}_{\Lambda},z}$ denote the Jacobians of the constraint sets  \( \mathcal{C}_{\mathcal{F}} \) and \( \mathcal{C}_{\Lambda} \) with respect to the coordinates of the object 
$z = \begin{bmatrix}
    x & y & \theta
\end{bmatrix}^\top$ : 
\begin{align}
    J_{\mathcal{C}_{\mathcal{F}},z}^{\top} &= \begin{bmatrix}
        -\sin(q_{1} ) & \sin(q_{2}+q_3 )  \\ \cos(q_{1}) &\cos(q_{2}+q_3)\\ 0&0
    \end{bmatrix}, \label{JFZ}
    \\
    J_{\mathcal{C}_{\Lambda},z}^{\top} &= \begin{bmatrix}
        \cos(q_{1}) & -\cos(q_{2}+q_3) \\ \sin(q_{1}) & \sin(q_{2}+q_3) \\ -R & R
    \end{bmatrix}. \label{lambdaFZ}
\end{align}

Moreover, $u_1$ and $u_2$ are the control torque inputs applied at the bases of the index and thumb fingers, and $\tau_3$ is the torque generated by the passive flexure joint in the index finger. Assuming linear flexure stiffness $k_3$, the torque $\tau_3$ is defined 
\begin{align}
    \tau_3 = k_3 (q_{3}-q_{3,0}), \label{torq}
\end{align}
where $q_{3,0}$ denotes the initial flexure deflection.
\section{Control design}
The combined gripper--object system has $n_\zeta=n_q+n_z=6$
generalized coordinates.
The $n_c=4$ geometric constraints introduced in Section VI reduce the degrees of freedom to
              $n_\zeta-n_c=2.$
The system is actuated at the base joints of the index and thumb fingers. The corresponding control input is given by
           \[
U = \begin{bmatrix} u_1  \\ u_2 \end{bmatrix},
\]  
where $u_1$ and $u_2$ denote the torques applied at these joints.
Since $n_\varphi=2$, the number of control inputs matches the degrees of freedom of the system restricted to the constraint manifold, thereby satisfying Assumption~\ref{assum}.

To apply Theorem~\ref{theo}, the target equilibrium configuration is characterized through the equilibrium equations \[g(\zeta) =
\begin{bmatrix}
    g_{m} \\[2pt]
    g_o
\end{bmatrix}=0. \]  
In this case study, 
the target equilibrium configuration corresponds to a grasp in which the tangential contact forces vanish and the normal contact forces at both contacts are equal to a prescribed value $F_d>0$. The corresponding contact force vector is given by

\[
\mathcal{F}_d = 
\begin{bmatrix}
f_d & f_d & 0 & 0
\end{bmatrix}^\top.
\]
Since the constraint manifold is two-dimensional, two equilibrium conditions are sufficient to determine the target equilibrium configuration.
According to the equilibrium formulation introduced in Section III, the first scalar condition is associated with the passive flexure joint and is given by
\begin{align}
    g_{m} & = \tau_3 - S_{\psi} J_{\mathcal{C},q}^\top \mathcal{F}_d \notag \\
    &
    = \tau_3 + d_2 f_d. \label{gpsi}
\end{align}
The second equilibrium condition follows from the static balance of the object, \eqref{eom-o1}, upon substituting the desired contact force vector $\mathcal{F}_d$.  This yields
\begin{align}
    J_{\mathcal{C},{z}}^{\top} \, \mathcal{F}_d  = 0 ,
\end{align}
which expands into three scalar equations:
\begin{align}
      - f_d  \begin{bmatrix} \sin( q_1 ) \\ -\cos(q_1  ) \\ 0 \end{bmatrix} + f_d  \begin{bmatrix} \sin(q_{2}+q_3 ) \\ \cos(q_{2}+q_3) \\ 0 \end{bmatrix} = 0. 
     \label{eom_31}
\end{align}
These three equations are satisfied under the following condition:
\begin{align}
    g_o = q_{1}+q_{2}+q_{3} - \pi =0. \label{gzeta}
\end{align}
For the considered gripper--object system, the control law \eqref{u} takes the following form:

\begin{align}
    U &=  - K_d \begin{bmatrix}
        \dot{q}_1 \\ \dot{q}_2
    \end{bmatrix}- \tilde{\mathcal{J}}_{\zeta , \varphi}^\top \times \notag \\
      &\{ \begin{bmatrix}
\mathbf{1}_{3} \\[4pt]
\mathbf{0}_{3}
\end{bmatrix}\, K_p\, g_o
    - \begin{bmatrix}
I^{3\times 3} \\[6pt]
0^{3\times 3}
\end{bmatrix} \, J_{\mathcal{C},q}^{\top}\, f_d\,\begin{bmatrix}
\mathbf{1}_{2} \\[4pt]
\mathbf{0}_{2}
\end{bmatrix} \notag
\\
&
-\mathcal{J}_J(\zeta)^\top \, (\begin{bmatrix} 0 \\ 1 \\ 0\end{bmatrix} K_c g_{m} \otimes f_d\,\begin{bmatrix}
\mathbf{1}_{2} \\[4pt]
\mathbf{0}_{2}
\end{bmatrix}) \}, \label{u_case}
\end{align}
where $K_d = diag(k_{d1},k_{d2})$ is a positive control gain while $K_c = \frac{1}{k_3}$ is the compliance of the flexure joint. 
Substituting the explicit expressions of $J_{\mathcal{C},q} $ and $\mathcal{J}_J$ derived in Section VI yields

\begin{align}
     U &=  - K_d \begin{bmatrix}
        \dot{q}_1 \\ \dot{q}_2
    \end{bmatrix}
    \notag \\
    &- \tilde{\mathcal{J}}_{\zeta , \varphi}^T 
      \{ 
      \begin{bmatrix}
1 \\1\\1\\0\\0\\0
\end{bmatrix}\, K_p\, g_o + \begin{bmatrix}
    0 \\ 1 \\ 1 \\0\\0\\-1
\end{bmatrix}{ f_d} K_c g_m+ \begin{bmatrix}
    0 \\ 0 \\ 1 \\ 0 \\ 0 \\ 0
\end{bmatrix} f_d d_2 
      \}. \label{u_case_2}
\end{align}

According to Theorem~\ref{theo}, the controller~\eqref{u_case_2} renders the equilibrium point locally asymptotically stable provided that the regularity conditions stated in Proposition~\ref{prop} are satisfied. 
\begin{table}[h!]
\centering
\caption{Initial conditions and target equilibrium point}
\label{table_zeta}
\begin{tabular}{lcccc}
\hline
Description & $q_1$ & $q_2$ & $\dot{q}_1$ & $\dot{q}_2$ \\
\hline
Target equilibrium point & 1.7481 & 1.18 & NA & NA \\
Initial condition 1 (IC1)      & 1.2028 & 1.5176 & 0 & 0 \\
Initial condition 2 (IC2)      & 1.8039 & 0.9329 & 0 & 0 \\
\hline
\end{tabular}
\end{table}
For the considered gripper--object system, which belongs to the class of constrained Euler--Lagrange systems addressed in the proposed framework, these conditions are verified in Appendix \ref{appendix:local}. In particular, the matrix $M_g$ is shown to be full rank in a neighborhood of $g =
\begin{bmatrix}
g_m &
g_o
\end{bmatrix}^\top
= 0,$ and the Jacobian matrix $M_\zeta$ is nonsingular at the equilibrium configuration $\zeta = \zeta^*$, which for this case study is calculated and presented in the Table.~\ref {table_zeta}.
Consequently, the equilibrium configuration $ \zeta^*$ is locally unique, and the corresponding equilibrium point $(\zeta^*, 0)$
of the closed-loop system is locally asymptotically stable.
\section{Numerical Results}
To demonstrate the performance of the designed controller, the system described in \eqref{eom-g1}--\eqref{eom-o1} is evaluated through numerical simulation in Simulink.
Fig.~\ref{traj} illustrates the system's trajectory over time for the two initial conditions listed in Table~\ref{table_zeta}. In both cases, the system, starting at \(t=0\), converges to the same equilibrium point, reaching near-equilibrium by \(t = 10~\mathrm{s}\), as expected.
\refstepcounter{figure}
\begin{center}    \includegraphics[width=0.48\textwidth]{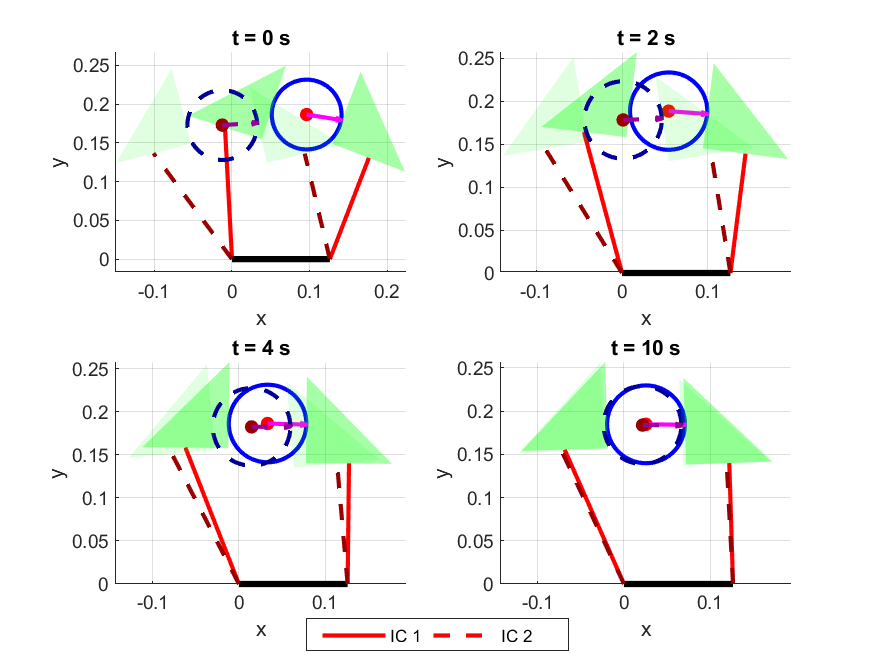}
\end{center}
\textbf{Figure \thefigure.} System's trajectory evolving from two different initial points (IC1 and IC2) to the equilibrium point.
\label{traj}

The control inputs of the system for the two scenarios, which correspond to the torques applied to the bases of the fingers, are shown in Fig.~\ref{control}. As depicted, the control effort is smooth and remains within acceptable limits, indicating effective and stable performance of the designed controller.
\refstepcounter{figure}
\begin{center}    \includegraphics[width=0.48\textwidth]{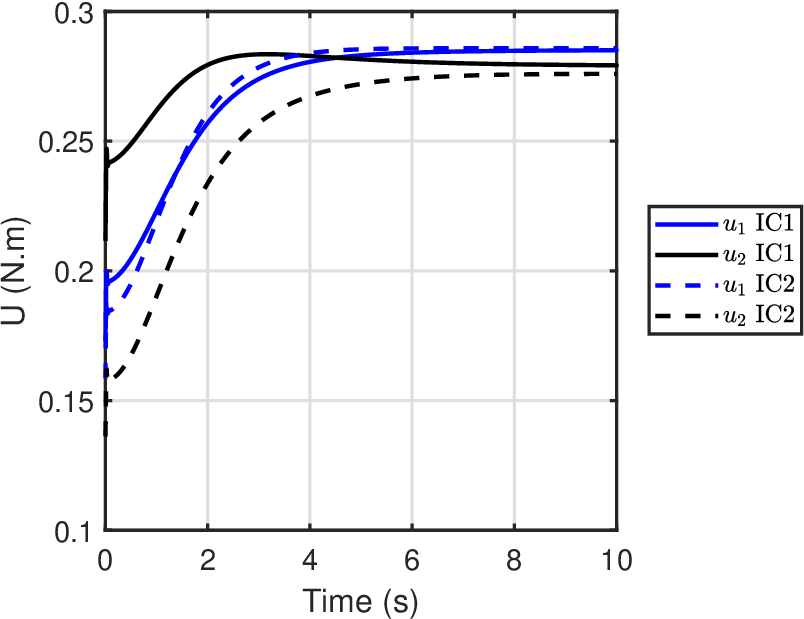}
\end{center}
\textbf{Figure \thefigure.} Control inputs $u_1$ and $u_2$ for the left and right fingers, respectively. Solid lines represent the first initial condition, while dashed lines indicate the second.
\label{control}

\begin{figure*}[!t]
\centering
\resizebox{0.7\textwidth}{!}{%
\begin{minipage}{\textwidth}
    \centering
    \subfloat[][%
    \label{fig:a}]{
        \includegraphics[width=0.44\textwidth]{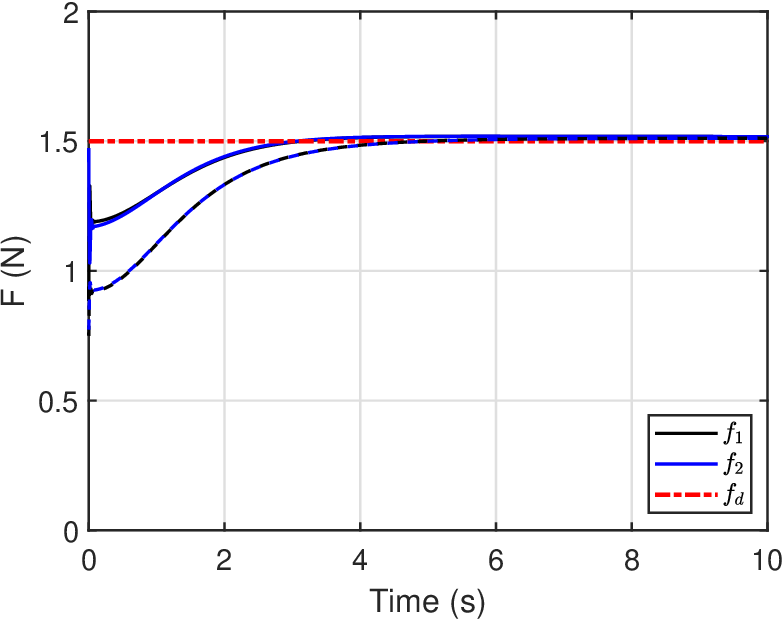}
    }
    \hfill
    \subfloat[][%
    \label{fig:b}]{
        \includegraphics[width=0.44\textwidth]{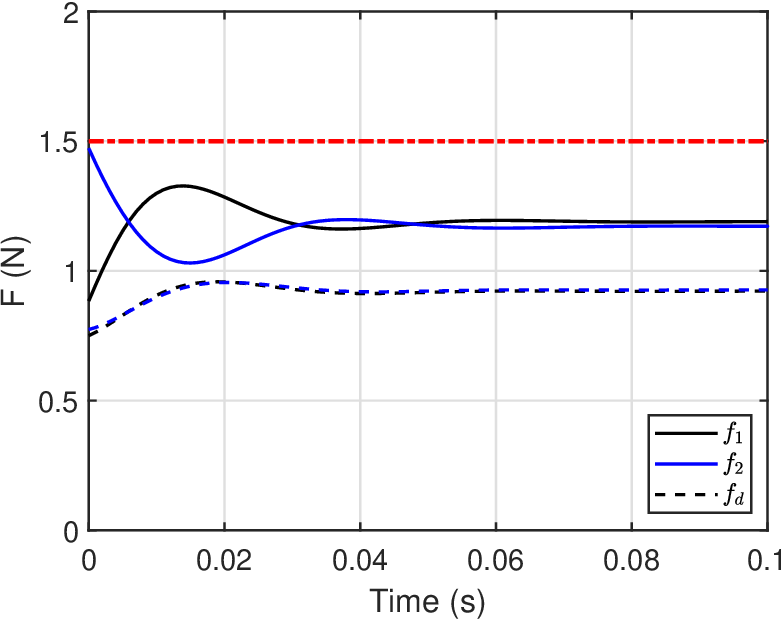}
    }
    \\[1ex]

    \subfloat[][%
    \label{fig:c}]{
        \includegraphics[width=0.44\textwidth]{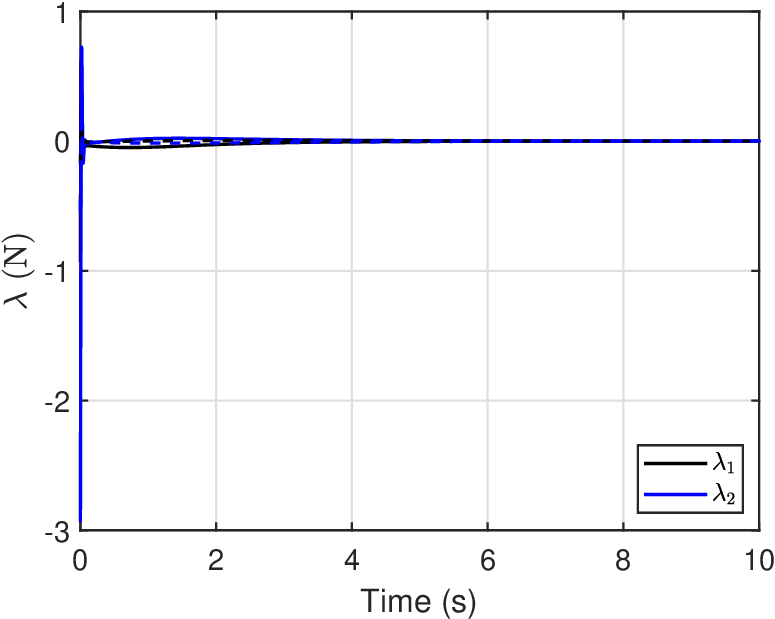}
    }
    \hfill
    \subfloat[][%
    \label{fig:d}]{
        \includegraphics[width=0.44\textwidth]{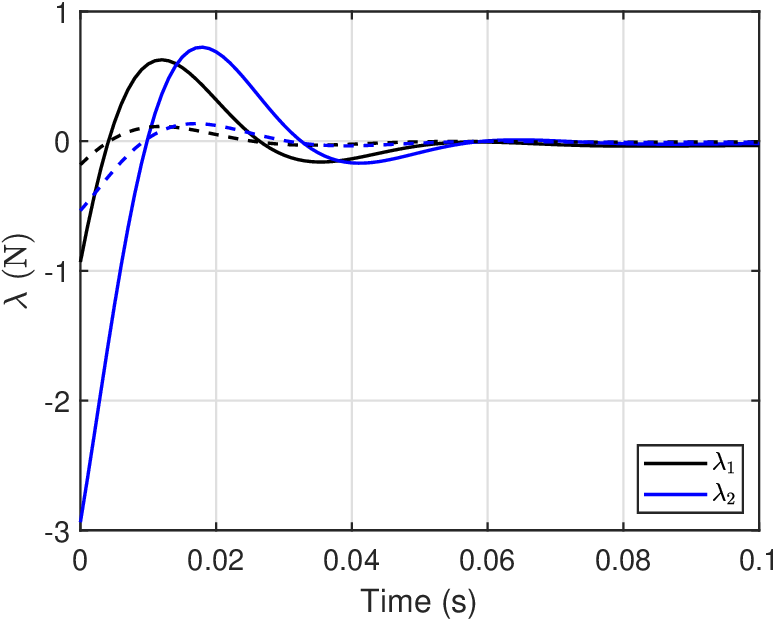}
    }
\end{minipage}}
\caption{Contact forces for two different initial conditions. (a) Normal contact forces. (b) Zoomed-in view of the normal contact forces. (c) Tangential contact forces. (d) Zoomed-in view of the tangential contact forces. Solid lines correspond to the first initial condition, while dashed lines correspond to the second.}
\label{F}
\end{figure*}

The internal contact forces resulting from the designed controller are shown in Fig.~\ref{F} for two initial conditions, IC1 and IC2. As observed in both scenarios, the normal forces converge to the desired contact forces rapidly, reaching the target values within approximately 10 seconds, while the tangential forces approach zero, validating the expected behavior.

\begin{figure*}[!t]
    \centering
    \subfloat[\label{figleft}]{
    \includegraphics[width=0.44\textwidth]{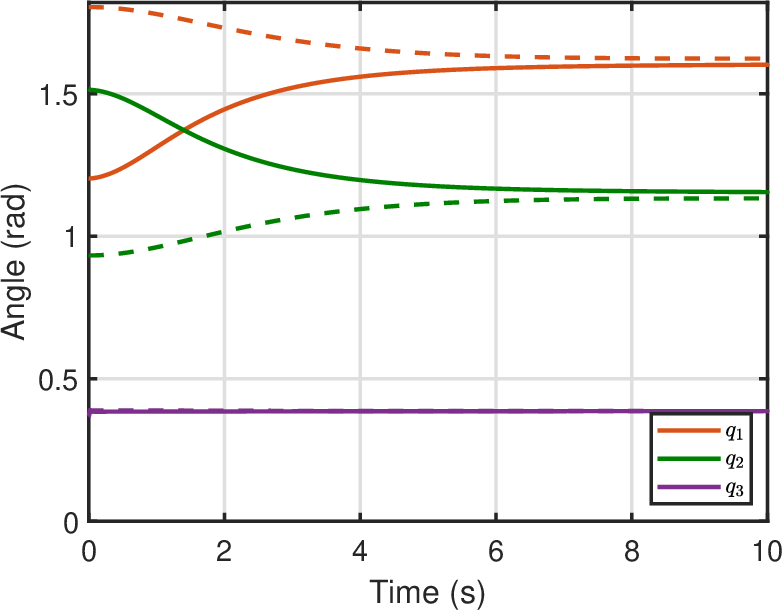}}
    \hfill
    \subfloat[\label{figright}]{
     \includegraphics[width=0.48\textwidth]{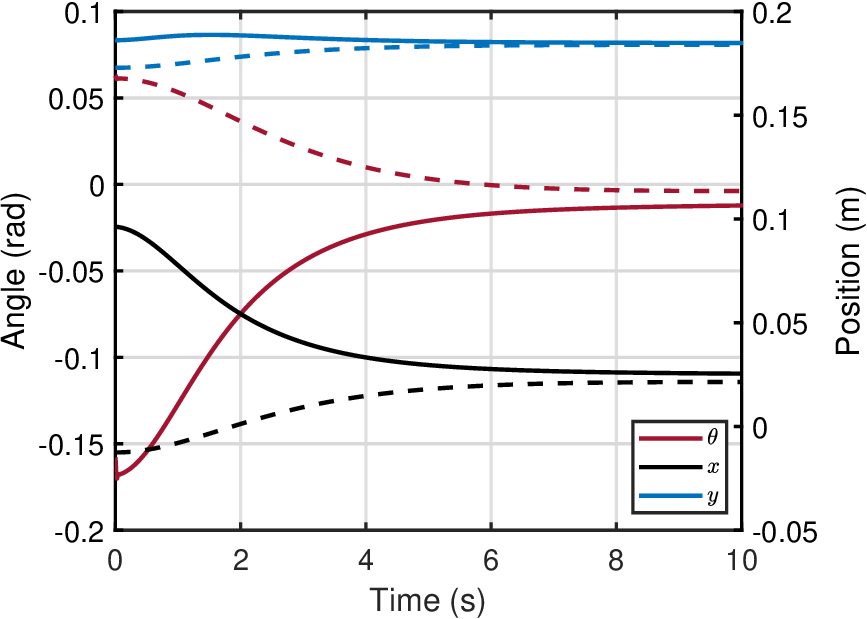}
    }
    \caption{System coordinates during control under two initial conditions: (a) gripper coordinates, (b) object coordinates. Solid lines indicate the first initial condition, and dashed lines indicate the second.}
    \label{Z}
\end{figure*}

The system coordinates are depicted in Fig.~\ref{Z} for two different initial conditions. As also shown in Fig.~\ref{traj}, the corresponding system coordinates in both scenarios approach each other and exhibit a smooth convergence to the target equilibrium point.

\section{Conclusion and future work}
In this study, a control framework is proposed to regulate the contact forces within a gripper--object interaction system that has a flexure-based underactuated gripper and satisfies the actuation criterion. The actuation criterion implies that the number of constraints reduces the independent coordinates of the gripper--object system to equal the number of actuators. The method is exemplified by the case of a thumb--index flexure-based gripper pinching a circular object constrained on a planar surface. The controller was proven to achieve stability as well as the desired force-regulation performance, and simulations confirmed the expected results.

While this paper has successfully demonstrated stability, another critical aspect to address is safety. Limiting the maximum force exerted by the gripper on the object can ensure safe interaction and is crucial in many applications, especially when handling delicate or fragile items that can be easily damaged if the contact force exhibits a high overshoot during regulation. Furthermore, as mentioned earlier, throughout the paper it is assumed that sufficient friction is always available to ensure rolling and to prevent sliding between the fingers and the object. Although this assumption is not unrealistic, the system may still be at risk of slipping during the initial phase of the trajectory where the friction force peak. To ensure that the force always remains below the maximum allowable limit and to make the system more robust to low-friction surfaces and less sensitive to the selection of initial conditions, future work will focus on incorporating safety constraints to prevent slipping scenarios, even when friction is limited.
\appendix
\FloatBarrier
\section{Derivation of the Pointwise Constraints}
\label{appendix:constraints}
\begin{figure*}[!t]
    \centering
    \subfloat[Overall grasping configuration with finger joint angles, link lengths, and contact points.\label{appfigleft}]{
        \includegraphics[width=0.48\textwidth]{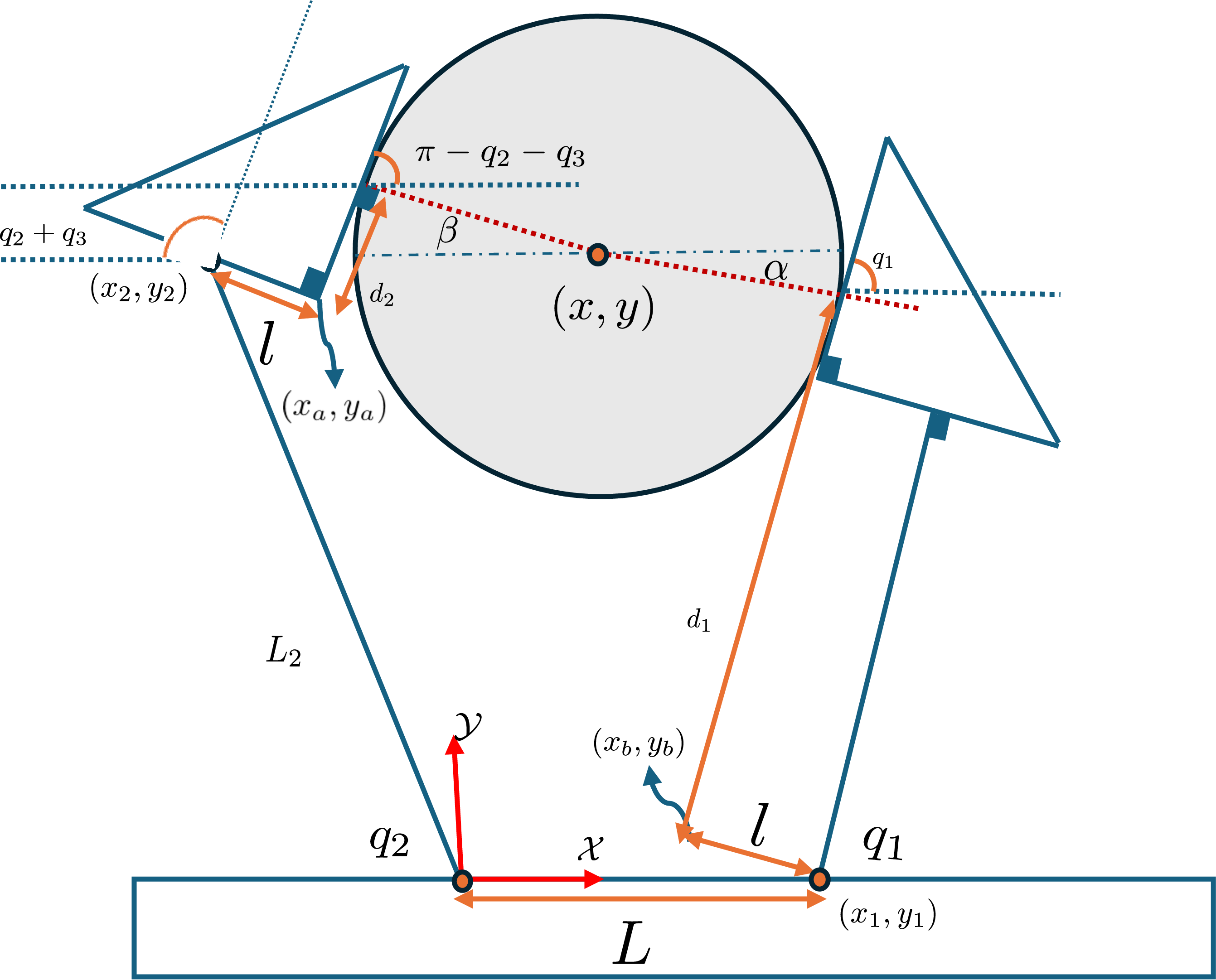}
    }
    \hfill
    \subfloat[Expanded view of the contact geometry used to compute angles, distances, and constraints between the fingertips and the object.\label{appfigright}]{
        \includegraphics[width=0.48\textwidth]{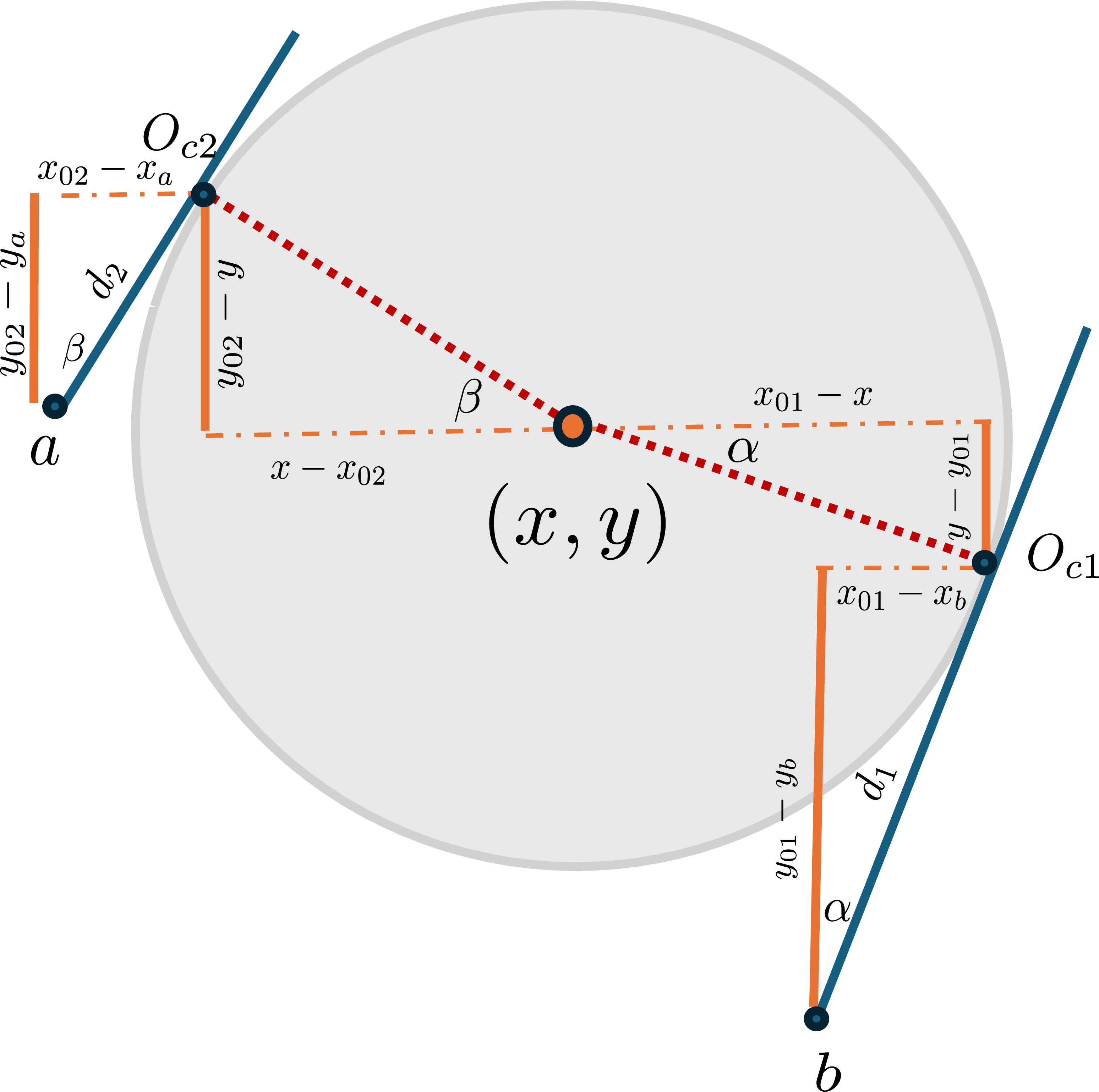}
    }
    \caption{Illustration of the geometric relations involved when the index--thumb gripper encloses a circular object.}
    \label{fig:combined2}
\end{figure*}

    Denoting the location of contact points by $O_{c1} = \begin{bmatrix}
    x_{01} & y_{01}
\end{bmatrix}$ and $O_{c2} = \begin{bmatrix}
    x_{02} & y_{02}
\end{bmatrix}$ at the thumb and index finger, respectively, as illustrated at Fig.~\ref{appfigleft}. These locations can be expressed in the finger coordinates as

\begin{align}
&
x_{01} = L-l \sin(q_{1})+ d_{1} \cos(q_{1}),
\label{e3}
\\
&
y_{01} = l \cos(q_{1})+d_{1} \sin(q_{1}),
\\\notag
\\ 
&
    x_{02} = -L_{2} \cos(q_{2})+l \sin(q_{2}+q_{3})- d_{2} \cos(q_{2}+q_{3}),
    \label{e1}
\\
&
y_{02} =  L_{2} \sin(q_{2})+l \cos(q_{2}+q_{3})+d_{2} \sin(q_{2}+q_{3}).
\label{e4}
\end{align}
 If the angles of the lines connecting the center of the object to the contact points \(O_{c1}\) and \(O_{c2}\) are denoted by \(\alpha\) and \(\beta\) , respectively, as illustrated in Fig.~\ref{appfigright}, the pointwise constraints are calculated as follows:

\begin{align}
    &\mathcal{C}_1:= (x_{01}-x)cos(\alpha)+(y-y_{01})sin(\alpha) = R, \\
&
\mathcal{C}_2:= (x-x_{02})cos(\beta)+(y_{02}-y)sin(\beta) = R. 
\end{align}
From the schematic in Fig.~\ref{appfigright}, it is straightforward to conclude that:
\begin{align}
    &
     \alpha = \frac{\pi}{2} - q_{1}, \label{alpha} \\
     &
    \beta = q_{2}+q_{3}-\frac{\pi}{2}, \label{beta}  
\end{align}
substituting the $\alpha$ and $\beta$ by their systems coordinate equavalent, the constraints are derived as
\begin{align*}
    \mathcal{C}_1&:= (x_{01}-x)sin(q_1)-(y_{01}-y)cos(q_1) - R \notag \\ & =0, \\
\mathcal{C}_2&:= (x-x_{02})sin(q_2+q_3)+(y-y_{02})cos(q_2+q_3)\\
&-R =0.
\end{align*}
\section{Derivation of the Rolling Constraints}
\label{appendix:d12}
\subsection{Derivation of $d_1$ and $d_2$}
The locations of the contact points $O_{c1} = \begin{bmatrix}
    x_{01} & y_{01}
\end{bmatrix}$ and $O_{c2} = \begin{bmatrix}
    x_{02} & y_{02}
\end{bmatrix}$ can also be expressed using the location of the center of the object as
\begin{align}
    & x_{01} = x + R cos(\alpha),
    \quad 
     y_{01} = y- R sin(\alpha), \label{o01}
    \\
    &
    x_{02} = x-R cos(\beta),
    \quad
    y_{02} = y + R sin(\beta). \label{o02}
\end{align}

The right corners of the phalanges of the index finger and thumb, designated as points \(A\) and \(B\), are located as follows:

\begin{align}
  & x_{b} = x_{1} - l \cos\!\left(q_{1}-\frac{\pi}{2}\right)
          = x_{1} - l \sin\!\left(q_{1}\right), \label{a1}\\
 &  y_{b} = y_{1} - l \sin\!\left(q_{1}-\frac{\pi}{2}\right)
          = y_{1} + l \cos\!\left(q_{1}\right), \label{a2}\\
 &  x_{a} = x_{2} +l \cos(q_{2}+q_{3}-\frac{\pi}{2})= x_{2}+l sin(q_{2}+q_{3}), \label{b1}\\
 &  y_{a} = y_{2}-l \sin(q_{2}+q_{3}-\frac{\pi}{2}) = y_{2}+l cos(q_{2}+q_{3}). \label{b2}
\end{align}

The distances \(d_1\) and \(d_2\), from the index and thumb contact points to the right-angle vertices of the distal phalanges, are formulated based on the location of the object's center:

\begin{align}
     & d_1 = (y_{01}-y_b)cos(\alpha)+(x_{01}-x_b)sin(\alpha), \label{d1} \\
     & d_2 = (y_{02}-y_a)\cos(\beta)+(x_{02}-x_a)\sin(\beta). \label{d2}
\end{align}
This expression can be further extended by substituting Eqs.~\eqref{o01}--\eqref{b2} and \eqref{alpha}--\eqref{beta} in \eqref{d1}--\eqref{d2}:
\begin{align}
    d_1 &=\cos \left(q_{1}\right)\,x +\sin \left(q_{1} \right)\,y 
    -L \,\cos \left(q_{1}\right), \label{d_1}
    \\
    d_2 &= \sin \left(q_{2}+q_{3} \right)\,y-L_{2} \,\cos \left(q_{3} \right)-\cos \left(q_{2}+q_{3} \right)\,x. \label{d_2}
\end{align}
\subsection{Derivation of $ C_3$ and $C_4$ }
Under the assumption of pure rolling with no slipping, the displacement between the fingertip and the link corner must match the arc-length traversed by the rolling contact point on the object's surface. This arc-length is given by:
\begin{align}
   & s_1 = R (\frac{\pi}{2} - \theta  -q_{1})  , \label{s1}
    \\
     &   s_2 =  R (\frac{\pi}{2} + \theta -q_{2}-q_{3})  .\label{s2}
\end{align}
Therefore, the rolling distances along each finger segment must satisfy 
\begin{align*}
    d_1 = c_1 - s_1, \quad d_2 = c_2 - s_2,
\end{align*}
where $c_1$ and $c_2$ are constants representing the initial values of $d_1$ and $d_2$ when $q_{1}+\theta = \frac{\pi}{2} $ and $ q_{2}+q_{3}-\theta=\frac{\pi}{2}$. 
Rearranging the above equations, the final form of the rolling constraints is:
\begin{align*}
    \mathcal{C}_3 & := d_1 - \{ c_1 - R (\frac{\pi}{2} - \theta -q_{1}) \} =0, 
    \\
        \mathcal{C}_4 & := d_2 - \{c_2 - R (\frac{\pi}{2} + \theta -q_{2}-q_{3}) \} =0 .
\end{align*}
\section{Local uniqueness of the target equilibrium point$\zeta^*$}

\label{appendix:local}
The matrix $\mathbf{M}_g$ for this case is derived by extending the elements of Jacobian $\tilde{\mathcal{J}}_{\zeta , \varphi}^\top$ as follows:
\begin{align}
&M_g
 = \begin{bmatrix}
\sigma_1- \tilde{\mathcal{J}}_{\zeta , \varphi}(3,1)\,F_d
& \sigma_2
\\
\sigma_3 - \tilde{\mathcal{J}}_{\zeta , \varphi}(3,2)F_d
& \sigma_4 
\end{bmatrix},
\\
&
\text{where} \notag \\
&
\sigma_1 = \dfrac{R\,F_d}{k_1} \bigl(\tilde{\mathcal{J}}_{\zeta , \varphi}(6,1) - \tilde{\mathcal{J}}_{\zeta , \varphi}(3,1)\bigr), \notag
\\
&
\sigma_2 = - K_p ( 1 + \tilde{\mathcal{J}}_{\zeta , \varphi}(3,1)), \notag
\\
&
\sigma_3 = \dfrac{R\,F_d} {k_3} \bigl(\tilde{\mathcal{J}}_{\zeta , \varphi}(6,2) - 1 - \tilde{\mathcal{J}}_{\zeta , \varphi}(3,2)\bigr), \notag
\\
&
\sigma_4 = - K_p ( 1 + \tilde{\mathcal{J}}_{\zeta , \varphi}(3,2))
- \tilde{\mathcal{J}}_{\zeta , \varphi}(3,2)\,F_d\,d_2. \notag
\end{align}
Evaluating the nonlinear matrix $\mathbf{M}_g$ at the equilibrium point $g_0 = g_m = 0$, we define
\begin{align}
& \mathbf{M}_g^* = 
\begin{bmatrix}
\sigma_1 + \dfrac{R F_d}{k_3}\,\sigma_3
&
K_p(\sigma_1 - 1)
\\
1 - \dfrac{R F_d}{k_3}\,\sigma_4 - \dfrac{L_{2}\sigma_2}{d_2}
&
- \dfrac{K_p L_{2}\sigma_2}{d_2}
\end{bmatrix},
\label{eq:two-column-matrix}
\end{align}
where,
\begin{align*}
&\sigma_1 = \dfrac{d_1 }{d_2}, \notag\\
& 
\sigma_2 = \cos( q_2 + q_3), \notag 
\\
&
\sigma_3 = \sigma_1 + \dfrac{l}{2R}
+ \dfrac{ld_1}{2 R d_2}, \notag 
\\
&
\sigma_4 = \dfrac{L_{2}\sigma_2}{d_2}
+ \dfrac{L_{2}(l\sigma_2 - d_2\sin( q_2 + q_3))}{2 R d_2}
- 1 . \notag
\end{align*}

 As $M^*$ is full rank, therefore 
$g = \begin{bmatrix}
    g_m \\ g_o
\end{bmatrix} =0 $ is  unique in a neighborhood of the $g = 0$. 

Similarly, the matrix $M_\zeta$ can be computed for the case study. Upon substituting the values from Tables~\ref{table} and~\ref{table_zeta}, the value of this matrix at $\zeta = \zeta^*$ is obtained as
{\footnotesize
\begin{align*}
&M_\zeta^* = \\
&
\begin{bmatrix}
-0.2 & 0 & 0 & -0.98 & -0.18 & 0\\
0 & -0.18 & -0.027 & 1.0 & 3.2\times 10^{-3} & 0\\
0.04 & 0 & 0 & -0.18 & 0.98 & -0.045\\
0 & -0.014 & 0.05 & -3.2\times 10^{-3} & 1.0 & 0.045\\
0 & 0 & 10.0 & 0 & 0 & 0\\
1.0 & 1.0 & 1.0 & 0 & 0 & 0
\end{bmatrix}.
\end{align*}}
This matrix is full rank; hence, by Proposition~\ref{prop}, the equilibrium $\zeta^*$ is locally unique.

\bibliographystyle{cas-model2-names}


\bibliography{myref}

\end{document}